# AI-Native Networks for the Intelligent Internet: Architecture, Key Technologies, and Future Directions

Kexian Liu[1]，Zhengjie Sun[1]，Jiasen Wang[1]，Shanqing Jiang[1]，Shuo Wang[1,2]，Tao Huang[1,2]

1. Purple Mountain Laboratories, Nanjing 211111, China
2. State Key Laboratory of Networking and Switching Technology, Beijing University of Posts and Telecommunications, Beijing 100876, China

**Abstract:** The development of the intelligent Internet and the Internet of Agents has created new requirements for network autonomy, deterministic transmission, and computing resource coordination in emerging workloads such as large-model training and inference and multi-agent collaboration. To address the limited integration of artificial intelligence (AI) into existing network architectures, difficulties in cross-domain resource coordination, and inadequate quality-of-service assurance for intelligent workloads, this paper reviews emerging requirements, related research, industrial developments, and standardization efforts and proposes an AI-native network architecture jointly driven by AI for Networking and Networking for AI. The architecture comprises a heterogeneous resource layer, a data and knowledge plane, an intelligent function layer, and a service exposure layer, with a self-enhancement loop and performance gain evaluation mechanism to support the co-evolution of network autonomy and AI workload support. We elaborate its key technologies: AI-enhanced in-network computing, deterministic transport over converged optical and packet networks, network knowledge framework construction, large-model-based network reasoning and decision-making, simulation-based validation using network digital twins, multi-agent collaboration for network autonomy, integrated transmission, computing, and inference, and agent interconnection and service exposure. We discuss three representative applications: autonomous network operations and maintenance, device-network collaborative inference, and collaborative agent services. Finally, we outline future directions in agent-native networks, AI-native computing-network convergence, and cognitive digital twin networks.

Corresponding author: Shuo Wang, shuowang@bupt.edu.cn. Funding: None.

## 0 Introduction

Artificial intelligence (AI), exemplified by large language models (LLMs), is driving the evolution of the Internet toward greater intelligence. On the one hand, network construction and operations are shifting from manual configuration and add-on optimization toward intelligence-driven, autonomous closed-loop operation. On the other hand, emerging AI workloads, including large-model training and inference and multi-agent collaboration, impose increasingly stringent requirements on network connectivity, computing resource coordination, and service quality assurance. The relationship between networking and AI is thus evolving from conventional network support for AI workloads to mutual enablement and co-evolution.

The intelligent Internet and the Internet of Agents are important manifestations of this trend. The intelligent Internet represents an overarching vision for networking that emphasizes the integrated organization and on-demand coordination of connectivity, computing resources, data, and algorithms. The Internet of Agents, in which large numbers of autonomous agents become new participants in the network, constitutes an important application ecosystem built on the intelligent Internet. The International Telecommunication Union (ITU) has identified AI and communication as one of six IMT-2030 (6G) usage scenarios [1], and the Third Generation Partnership Project (3GPP) has systematically incorporated AI-native capabilities into its 6G requirements in Technical Report (TR) 22.870 [2]. Network intelligence has become a global industry consensus.

Nevertheless, existing networks still predominantly employ AI as an add-on. For example, AI capabilities such as the Network Data Analytics Function (NWDAF) in the 5G core [3] and RAN Intelligent Controllers (RICs) in O-RAN are superimposed on existing architectures as additional functional modules. Fragmented data, difficulties in cross-domain coordination, and incomplete lifecycle coverage make it difficult to support the ubiquitous intelligence and real-time autonomy required by the intelligent Internet and the Internet of Agents. Meanwhile, the coexistence of multiple network generations and the proliferation of services substantially increase the complexity of configuration, optimization, and fault handling. Traditional operations based on human expertise and work orders struggle to achieve the self-configuration, self-optimization, and self-healing objectives of the intelligent Internet. To address these challenges, industry and academia widely recognize the need for an AI-native network in which AI is a core architectural component [4][5].

The ITU Telecommunication Standardization Sector (ITU-T) Focus Group on AI-Native Networks (FG-AINN) describes an AI-native telecommunication network as a network that integrates AI as a core component to enable new value-added services and enhance the performance of the network and its services [4]. According to the group's work, the defining criterion of an AI-native network is not whether it uses LLMs, but whether AI is deeply integrated into the network architecture and spans the entire lifecycle of network components, functions, applications, and services. Specifically, AI should not only perform independent data analysis and assist optimization but also be integrated into network function design, deployment, operation, and maintenance. This integration establishes a unified set of AI capabilities encompassing model training, deployment, inference, monitoring, and updating, and supports coordinated interactions between network functions and AI capabilities [5][6][7]. AI thereby becomes integral to autonomous operation, dynamic adaptation, and new value-added services rather than a detachable optimization tool.

From the perspective of architectural design and capability development, AI-native networking differs from conventional add-on intelligence in five principal respects [5][8]. First, architectural placement shifts from independent analysis and optimization modules to deep integration with network architecture and functions. Second, lifecycle coverage expands from localized operational optimization to intelligence across network design, deployment, operation, and maintenance. Third, data and knowledge management shifts from fragmented collection and management to unified data governance, shared data resources, and network knowledge support. Fourth, optimization objectives expand from improving existing network performance metrics to supporting emerging AI workloads and value-added services. Fifth, interoperability evolves from relatively isolated vendor-specific implementations toward cross-vendor coordination based on standardized interfaces, model management, and capability descriptions.

AI-native networks are driven by two complementary directions: (1) AI for Networking integrates AI into network planning, operation, and maintenance to enhance network intelligence and autonomy; (2) Networking for AI supports AI workloads by providing deterministic, high-bandwidth, low-latency, highly reliable connectivity and coordinated computing resources [9]. Together, these directions establish AI-native networks with both intrinsic intelligence and AI workload support capabilities. Their interaction further creates a self-enhancement loop: (1) network operational data support model training and optimization, and the models improve network performance; (2) the optimized network supports more AI workloads, whose data in turn drive model refinement, promoting the co-evolution of networking and AI.

This paper investigates AI-native networks for the intelligent Internet. We examine the evolution of the intelligent Internet and the Internet of Agents and their emerging requirements for network infrastructure, and review developments in academic research, standardization, and industrial applications. On this basis, we propose an AI-native network architecture jointly driven by AI for Networking and Networking for AI, specify the roles and interactions of the heterogeneous resource layer, data and knowledge plane, intelligent function layer, and service exposure layer, and present a self-enhancement loop and performance gain evaluation mechanism for the co-evolution of network autonomy and AI workload support. We further elaborate the key technologies associated with each architectural layer, examine representative applications including autonomous network operations and maintenance, device–network collaborative inference, and collaborative agent services, and discuss future research directions.

# 1 Overview

## 1.1 Evolution of the Intelligent Internet and the Internet of Agents

(1) The intelligent Internet: From connectivity pipes to an intelligent platform

The intelligent Internet is a new form of networking that integrates and jointly schedules four elements—connectivity, computing resources, data, and algorithms—with intelligence as its organizing principle. Whereas the conventional Internet primarily aims to transmit bits, the intelligent Internet centers on understanding intent, scheduling resources, and delivering intelligence, transforming the network from a faster pipe into an intrinsically intelligent platform.

Four main factors drive the development of the intelligent Internet. First, in terms of architecture, existing AI capabilities are mostly deployed as independent modules, with inadequate cross-domain data sharing and coordination. Second, in terms of service demand, large-model inference and agent applications drive networks toward high bandwidth, low latency, and deterministic guarantees. Third, in terms of operations and maintenance, the coexistence of multiple generations and emerging services increases operational complexity beyond what traditional manual practices can readily accommodate. Fourth, in terms of standards evolution, IMT-2030 has established the direction of network–AI integration.

(2) The Internet of Agents: An application ecosystem built on the intelligent Internet

Agents are evolving from isolated task execution units into interactive entities capable of autonomous perception, decision-making, and collaboration, becoming new participants in networks. Multi-agent conversation frameworks have demonstrated the feasibility of completing complex tasks through role specialization and interactive collaboration [10]. For agent interconnection, industry and academia have proposed specifications including the Model Context Protocol (MCP) [11], Agent2Agent (A2A) protocol [12], and Agent Network Protocol (ANP) [13]. China has also issued national standardization guidance documents for technologies such as the overall architecture of agent interconnection [14][15][16].

The interaction paradigm of the Internet of Agents differs fundamentally from that of the conventional Internet. Network participants shift from humans and applications to large numbers of autonomous agents; interaction semantics evolve from data request–response to capability discovery, task negotiation, and collaborative fulfillment; and traffic exhibits frequent, bursty machine-to-machine interactions of mixed durations. ITU-T has approved a recommendation on an agent interoperability framework, and Chinese national guidance documents also specify corresponding requirements for agent interactions [17][18].

(3) Relationship and evolution of the intelligent Internet and the Internet of Agents

Rather than being parallel concepts, the intelligent Internet and the Internet of Agents have a vertically integrated relationship between network form and application ecosystem. The intelligent Internet is the overarching network form, addressing how to make the network and the broader digital ecosystem intelligent and providing connectivity, computing resources, data, and model services for large-scale agent operation. The Internet of Agents is an application ecosystem built on the intelligent Internet that addresses how intelligent entities interconnect and collaborate. Conversely, requirements for frequent inter-agent communication, capability discovery, and cross-domain collaboration shape the capability objectives of the intelligent Internet and drive upgrades to network infrastructure.

As the number of agents grows at scale, agent traffic can be expected to reshape the network workload composition, with token streams generated by machine-to-machine interactions becoming an important component of network traffic. Networks must both provide high-quality support for agent workloads and leverage agent technologies for their own efficient operation. This is the central challenge that AI-native networks must address.

(4) Core network requirements of the intelligent Internet and the Internet of Agents

1) Ubiquitous intelligence provisioning. Like connectivity, AI capabilities need to become fundamental network services, accessible on demand anywhere in the network. They support the network's own prediction, control, and optimization and provide AI as a Service (AIaaS) to external applications. In exposing network capabilities as services, GSMA Open Gateway and CAMARA are reducing interface adaptation costs for cross-operator capability invocation through open application programming interfaces (APIs) [19][20].

2) Massive concurrent agent interactions. The registration, discovery, negotiation, and collaboration

of large numbers of agents will generate highly concurrent, low-latency machine-to-machine sessions, requiring networks to support microsecond-scale task negotiation and management of large numbers of concurrent connections.

3) Cloud–edge–device computing coordination. The computing demand of large-model training and inference is growing exponentially. Networks need to orchestrate computing resources distributed across clouds, edges, and devices to enable a three-tier division of AI processing in which computing and communication are jointly scheduled. The ITU-T computing power network architecture and the Internet Engineering Task Force (IETF) Computing-Aware Traffic Steering (CATS) framework provide foundations for standardization research on joint computing and network resource scheduling, addressing resource organization and service instance selection, respectively [21][22].

4) A service quality framework for AI workloads. User experience metrics for AI workloads extend beyond conventional throughput and latency. A quality of AI service (QoAIS) framework is needed to encompass metrics such as time to first token (TTFT), inter-token intervals, and inference latency, incorporating them into measurable, enforceable, and optimizable network objectives. Existing studies of large-model inference serving have optimized throughput, TTFT, and time per output token (TPOT) through key–value (KV) cache management and the disaggregation of prefill and decode stages, respectively, providing empirical evidence for constructing this metric framework [23][24].

## 1.2 Advances in AI-Native Networking Technologies

Network intelligence represents the convergence of several long-evolving technological trajectories across operations and maintenance, the air interface, and computing infrastructure. Early cognitive networking research explored adaptive networking mechanisms based on perception, learning, and reasoning, integrating learning with dynamic adaptation [25]. Intent-based networking (IBN) introduced a management paradigm in which declarations of service intent replace manual configuration; IETF RFC 9315 established a terminology baseline [26], and RFC 9316 further classified intents [27]. Early knowledge-plane research envisioned networks maintaining their own high-level knowledge models [28]. Knowledge-defined networking subsequently combined software-defined networking (SDN), data analytics, and AI, laying the theoretical foundation for data-driven network control [29]. Recent breakthroughs in large models and agent technologies have, for the first time, endowed these trajectories with cognitive and reasoning capabilities that can be deployed at scale, bringing network intelligence research into a period of convergence characterized by AI-native networking.

ITU-T FG-AINN is an important international platform for pre-standardization research on AI-native telecommunication networks. It has produced studies on terminology, network architecture, and standardization gaps, proposed candidate definitions of AI-native networks, and constructed conceptual relationship models using the Unified Modeling Language (UML). Some outcomes have been incorporated into new work items of ITU-T Study Group 13 (SG13), advancing standardization research [5]. For digital twins, ITU-T Y.3090 defines requirements and architecture for digital twin networks, providing a reference for network perception, simulation analysis, and closed-loop optimization [30]. Within 3GPP, Release 20 completed the study of 6G requirements, and TR 22.870 was approved as the first 6G study report on the Service and System Aspects (SA) side. AI-related use cases and requirements account for the largest share, and 6G AI is divided into an AI-native 6G system (AI for network) and enhanced support for AI applications (network for AI) [2]. Research on AI for the radio air interface has reached consensus on three major use cases: channel state information (CSI) compression and feedback, beam management, and positioning enhancement [31]. Through non-real-time and near-real-time RICs (Non-RT RIC and Near-RT RIC), and the dApp/E3 interface under study, O-RAN is progressively extending AI from an add-on at the management plane to the user plane; the O-RAN architectural specification adopted by the European Telecommunications Standards Institute (ETSI) provides a reference for the associated open architecture and interfaces [32]. ETSI Zero-touch Network and Service Management (ZSM) and Experiential Networked Intelligence (ENI) have examined, respectively, the role of agents in zero-touch management frameworks and multi-agent frameworks, moving agents from conceptual entities toward standardized architectural roles [33]-[34]. ETSI has also conducted a dedicated study on multi-agent frameworks for next-generation core networks [35].

The IMT-2030 (6G) Promotion Group identifies native intelligence as a core feature of 6G network architecture and continues to investigate intelligent-native 6G system design and experimental technology validation [36]. The China Communications Standards Association (CCSA), with autonomous networks as a major focus, has initiated projects on autonomous networks, knowledge graphs, agents, and large models for networking. It has published outcomes such as the Research Report on New-Generation Wireless Communication and Network Architecture for Native Intelligence [37], and has advanced the development of autonomous network maturity levels, assessment, and certification systems. CCSA has also specified technical requirements for AI-enabled telecommunication network architecture and general AI capabilities [38]. Furthermore, TM Forum and CCSA collaborate on autonomous network research, accelerating the alignment of domestic and international standards [39].

Among equipment vendors, Huawei has released an AI core network and advanced commercial deployment of telecommunications large models and digital twin solutions across multiple networks worldwide. ZTE has introduced its AIR solutions to advance autonomous networks from level 3 (L3) to level 4 (L4), while Nokia and Ericsson have collaborated with computing technology vendors on AI-RAN architecture development and commercial validation. With the increasing participation of computing technology vendors, AI-RAN is evolving toward cloud-based radio access, heterogeneous computing coordination, and integration of communications and AI workloads [40]. Among operators, Chinese operators have set goals for AI-native network foundations supporting self-configuration, self-optimization, and self-healing, and applications such as natural-language-driven operations and network-wide intelligent energy saving have been deployed at scale.

# 2 AI-Native Network Architecture

## 2.1 Architectural Design Principles

AI-native networking represents a new networking paradigm characterized by the deep integration of AI and networking technologies. Its defining feature is the incorporation of AI capabilities throughout the network architecture, infrastructure, and operational lifecycle, driving the transition from connectivity infrastructure to intelligent infrastructure and from rule-driven to intelligence-driven operation. Unlike conventional approaches that append AI modules to existing architectures, AI-native networks treat AI as an intrinsic property from the outset. They establish an architectural framework capable of autonomous cognition, decision-making, and coordination, as well as continuous evolution, for the Internet of Agents and future intelligent applications. The proposed architecture follows four fundamental design principles.

First, AI as an architectural primitive. AI is no longer a peripheral functional component but a fundamental starting point for network design. Architectural layering, interface definitions, and operational mechanisms are organized around the generation, exchange, and consumption of AI capabilities. Intelligence is intrinsic to the architecture rather than added to it.

Second, bidirectional driving forces. The architecture encompasses two capability domains: AI for Networking and Networking for AI. The former uses AI to enhance the network's cognition, decision-making, and execution, whereas the latter uses network capabilities to ensure the quality of AI workload support and service experience. Each reinforces and provides inputs to the other, creating a mutually reinforcing cycle of improvement.

Third, task-centric design. Network services are organized around application objectives rather than the establishment and maintenance of connectivity. User and system task intents, task descriptions, and service-level agreement (SLA) targets form the starting point for service provisioning. Resources, workflows, and evaluation are organized around the quality of task completion.

Fourth, coordination of four elements. Data, models, computing resources, and networks fall within a unified design and optimization scope. Joint modeling and coordinated scheduling across these elements avoid system-wide performance losses associated with isolated optimization of individual elements.

## 2.2 Overall Architecture

As shown in Fig. 1, the AI-native network architecture comprises, from bottom to top, a heterogeneous resource layer, a data and knowledge plane, an intelligent function layer, and a service exposure layer, complemented by a self-enhancement loop and performance gain evaluation mechanism spanning all layers. The heterogeneous resource layer provides physical resources such as computing, storage, and transmission. The data and knowledge plane organizes, manages, and shares network-wide data and knowledge assets. The intelligent function layer is the central hub of the architecture and contains the AI for Networking and Networking for AI capability domains. The service exposure layer provides an interface for users and applications, with task intent as the entry point.

Inter-layer interactions follow two basic information flows. The first is an upward state and data flow: operational states, telemetry, and execution traces from the heterogeneous resource layer are collected into the data and knowledge plane and then support modules of the intelligent function layer through training, retrieval, and state awareness. The second is a downward policy and control flow: policies generated in the intelligent function layer are validated and dispatched through successive layers for execution, and execution results and performance data are written back to the data and knowledge plane, establishing closed loops both within and between layers.

In addition to the inter-layer loops, the architecture contains two cross-domain cycles. First, AI for Networking continuously optimizes the network itself, improving its ability to support AI workloads. Second, Networking for AI carries AI traffic, while traffic and data generated during AI workload execution feed back into model training, strengthening the network's intelligence provisioning capabilities. These cycles correspond to the architectural paths in which AI optimizes the network and enhances AI workload support, and AI traffic and data feed back into model training, respectively. They instantiate the bidirectional design principle at the architectural level.

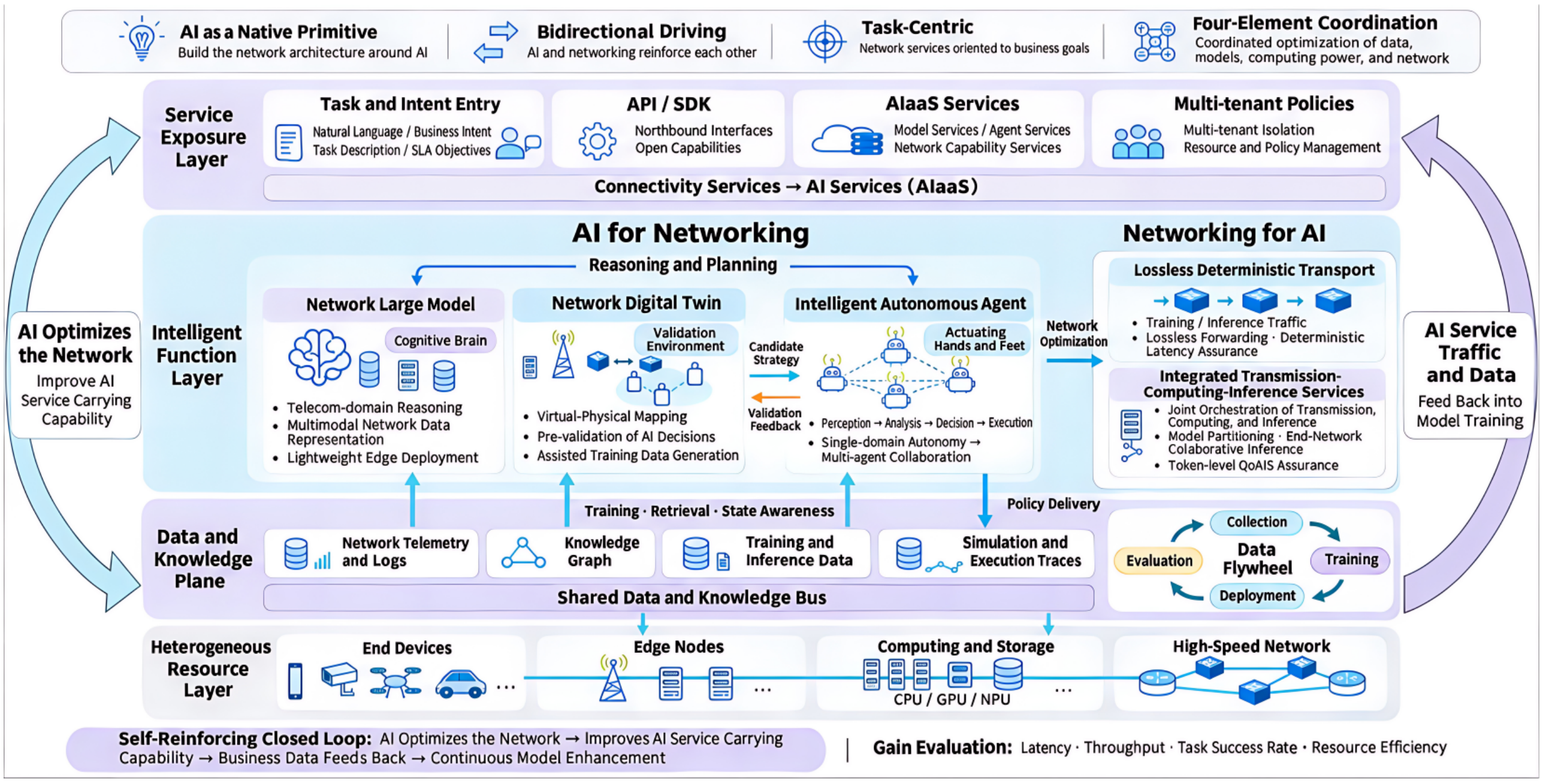

Fig. 1 AI-native network architecture

### 2.2.1 Heterogeneous Resource Layer

The heterogeneous resource layer forms the physical foundation of the AI-native network and comprises four resource categories: end devices, edge nodes, computing and storage, and high-speed networks. End devices are the sources of workloads and the points at which service experience is delivered. Edge nodes perform near-data processing, state aggregation, and lightweight inference and are key locations for distributing in-network intelligence toward the edge. Computing and storage resources encompass heterogeneous processing units, including central processing units (CPUs), graphics processing units (GPUs), neural processing units (NPUs), and associated storage systems, providing the physical substrate for model training and inference. High-speed networks interconnect and carry computing resources, data, and services; their bandwidth, latency, and reliability directly determine the quality of upper-layer workload support.

The heterogeneous resource layer is not merely a passive collection of resources. On the one hand, its network devices and edge nodes can host local intelligent processing capabilities, evolving from data forwarding nodes into intelligent infrastructure units capable of perception, processing, and coordination. On the other hand, its transmission resources need to provide lossless, deterministic guarantees for AI training and inference traffic. These features correspond to AI-enhanced in-network computing and deterministic transport over converged optical and packet networks, respectively, and jointly underpin the Networking for AI capability domain in the intelligent function layer.

### 2.2.2 Data and Knowledge Plane

Located between the heterogeneous resource layer and the intelligent function layer, the data and knowledge plane organizes and supplies network-wide data and knowledge assets. As shown in Fig. 1, it contains four core data asset categories: network telemetry and logs, knowledge graphs, training and inference data, and simulation and execution traces. A shared data and knowledge bus enables unified access and reuse across modules. Network telemetry and logs reflect real-time network operating conditions. Knowledge graphs organize domain knowledge, including protocols, topologies, configurations, and fault cases, into a form that supports interpretation, querying, and reasoning. Training and inference data provide corpora and samples for developing and refining large models for networking. Simulation and execution traces record the results of policy rehearsals and execution in live networks, providing evidence for closed-loop calibration and accountability tracing.

The data and knowledge plane provides three upward-facing services—training, retrieval, and state awareness—supplying training data to large models for networking, knowledge retrieval for reasoning and decision-making, and real-time states to autonomous network agents. Downward-facing interfaces collect states from the heterogeneous resource layer. The plane also receives execution traces after policy deployment to accumulate operational experience. Moreover, it organizes a data flywheel around four stages: collection, training, deployment, and evaluation. Models and policies deployed in production generate new data during service execution, which are evaluated and reintroduced into training, creating a self-enhancing supply chain that continuously converts data assets into model capabilities.

### 2.2.3 Intelligent Function Layer

The intelligent function layer is the central hub of the AI-native network, divided into AI for Networking and Networking for AI. The former addresses the network's own operational tasks through network state understanding, policy generation, simulation-based validation, and closed-loop execution. The latter supports AI workloads through lossless deterministic transmission and integrated transmission, computing, and inference services. The two domains are connected by a network optimization interface: AI for Networking applies optimization policies to Networking for AI to continuously improve the quality of its AI workload support.

(1) AI for Networking: Network autonomy capabilities

AI for Networking comprises three core modules: large models for networking, network digital twins, and autonomous network agents. They serve as the cognitive core, validation environment, and execution entities, respectively.

Large models for networking form the cognitive core. Given the highly specialized and tightly constrained nature of network scenarios, they need capabilities for telecommunications-domain reasoning, multimodal network data representation, and lightweight edge deployment. They perform reasoning and planning in autonomous workflows, providing cognitive findings and policy directions for global decision-making.

Network digital twins form the validation core. They construct parallel virtual environments through dynamic, high-fidelity mappings continuously synchronized with physical networks to validate AI decisions before deployment. They can also generate twin-based training data for the data and knowledge plane. During autonomous operation, a digital twin receives candidate policies from autonomous network agents and returns validation feedback after feasibility and risk assessment, enabling quantitative evaluation and interception of potentially risky AI decisions before they enter live networks.

Autonomous network agents form the execution core. They follow the basic paradigm of perception, analysis, decision-making, and execution, evolving from single-domain autonomy toward multi-agent collaboration. They dispatch policies, invoke tools, and perform operations, translating cognitive findings into network actions.

The three modules collaborate as follows. Large models for networking provide reasoning and planning support to autonomous network agents. The agents formulate candidate policies and submit them to network digital twins for pre-deployment simulation. Validated policies are dispatched and executed by the agents, with execution results written back to the data and knowledge plane; policies that fail validation are returned for revision. The three modules thus form an intra-layer cognition–validation–execution loop, allowing the uncertainty of AI decisions to converge within a controlled environment.

(2) Networking for AI: AI workload support capabilities

The Networking for AI domain addresses AI workload traffic and data and provides two core services.

First, lossless deterministic transmission. For model training and inference traffic, it provides lossless forwarding and deterministic guarantees for latency, jitter, packet loss, and bandwidth, making transmission quality within controlled network domains predictable and verifiable.

Second, integrated transmission, computing, and inference services. These encompass joint orchestration of transmission, computing, and inference, model partitioning and device–network collaborative inference, and token-level QoAIS assurance. The underlying principle is to integrate network transmission, computing resource scheduling, and model inference into a unified service chain, organizing resource provisioning around AI task completion quality rather than individual network metrics.

The two Networking for AI services do not exist independently of the resource layer. Lossless deterministic transmission relies on converged optical and packet transport, whereas integrated transmission, computing, and inference services rely on in-network computing and joint computing and network resource scheduling.

### 2.2.4 Service Exposure Layer

The service exposure layer provides the user- and application-facing interface of the AI-native network. Its principal objective is to shift the service paradigm from connectivity services to AIaaS. As shown in Fig. 1, this layer comprises four categories of components. The task and intent entry point receives task descriptions and SLA targets expressed as natural-language requests or service intents and converts them into structured requests that networks can process. APIs and software development kits (SDKs) provide northbound interfaces and exposed capabilities, enabling third-party systems to invoke network capabilities programmatically. AIaaS offers three service types: model services, agent services, and network capability services. Multi-tenant policies provide tenant isolation and unified resource and policy management, preserving security and service quality boundaries when multiple entities share a network.

The service exposure layer relies on the autonomy and workload support capabilities of the intelligent function layer and the knowledge supplied by the data and knowledge plane. It serves users, application agents, and industry applications. Through this layer, network capabilities such as paths, bandwidth, computing resources, model routing, and security policies are encapsulated as services, cataloged, and made invocable, allowing AI-native networks to evolve from connectivity provisioning platforms into agent-centric capability service platforms.

### 2.2.5 Self-Enhancement Loop and Performance Gain Evaluation

The AI-native network architecture is not a static stack of layers but a dynamic system capable of self-enhancement. As illustrated at the bottom of Fig. 1, the self-enhancement loop operates through four stages: AI optimizes the network, the network improves AI workload support, workload data feed back into training, and models are continuously enhanced. Improvements in AI for Networking increase network service quality, which expands the scale of AI workloads and the supply of data. Feedback from workload data further strengthens models and the knowledge framework, driving the next optimization cycle.

To make closed-loop operation measurable and conducive to convergence, the architecture includes a performance gain evaluation mechanism that quantitatively assesses optimization outcomes in terms of latency, throughput, task success rate, and resource efficiency. Evaluation results inform both policy-level trade-offs and rollback decisions and architectural capability evolution planning, so that self-enhancement remains oriented toward verifiable gains rather than unconstrained self-modification.

In summary, the architecture integrates network autonomy and AI workload support within a unified framework through a four-layer structure, two capability domains, a data foundation, and a closed-loop mechanism.

# 3 Key Technologies for AI-Native Networks

The heterogeneous resource layer includes AI-enhanced in-network computing and deterministic transport over converged optical and packet networks, forming the foundation for in-network intelligence and deterministic transport. The data and knowledge plane centers on constructing a network knowledge framework to support cognition. The intelligent function layer includes large-model-based network reasoning and decision-making, simulation-based validation using network digital twins, and closed-loop multi-agent collaboration for network autonomy. Together, these form the core of autonomy in the AI for Networking domain and, in conjunction with resource-layer technologies, support services in the Networking for AI domain. The service exposure layer encompasses agent identification and discovery, communication and invocation, orchestration and collaboration, and governance and auditing, supporting the Internet of Agents and the AIaaS ecosystem.

## 3.1 Heterogeneous Resource Layer: In-Network Intelligence and Deterministic Transport

### 3.1.1 AI-Enhanced In-Network Computing

AI-enhanced in-network computing is a key technology for transforming the heterogeneous resource layer from a data forwarding channel into an intelligent in-network processing plane. It aims to augment high-speed forwarding with enhanced forwarding, semantic awareness, lightweight inference, and computing coordination, evolving network devices from pure forwarding nodes into infrastructure units capable of local intelligent processing. Conventional in-network computing primarily serves communication-intensive scenarios such as high-performance computing, distributed machine learning, high-performance storage, and large-scale stream processing, focusing on offloading operators such as reductions, filtering, and deduplication to network devices to reduce communication overhead. AI-enhanced in-network computing instead targets AI-native scenarios such as foundation model serving, real-time multimodal interactions, and agent task-chain execution, additionally introducing traffic feature parsing, task type recognition, service semantics understanding, SLA class mapping, and lightweight model inference. It encompasses six aspects.

(1) Heterogeneous in-network intelligent nodes. According to deployment location and capability emphasis, these nodes fall into three categories. The first comprises nodes adjacent to compute nodes, including smart network interface cards (SmartNICs), data processing units (DPUs), and programmable data center switches, primarily responsible for protocol offloading, virtual switching, traffic classification, data filtering, state collection, and stream processing. The second comprises network forwarding and aggregation nodes, including programmable edge aggregation switches and key routing nodes with open interfaces, responsible for service flow identification, task identifier parsing, local state aggregation, policy enforcement, and differentiated forwarding guarantees. The third comprises computing access and coordination nodes, including computing access gateways, edge computing gateways, and service access nodes, responsible for heterogeneous computing access, capability registration, state reporting, service discovery, traffic steering, and scheduling policy execution. While maintaining high-speed forwarding performance, these nodes need four lightweight capabilities: traffic preprocessing, feature extraction, local inference, and coordination interfaces. This allows time-critical, data-local tasks suited to streaming to be performed earlier at network nodes.

(2) Mapping AI workload message semantics to network packet processing semantics. Conventional network devices process packets using headers, five-tuples, tunnel identifiers, and forwarding tables, without awareness of upper-layer message boundaries, task relationships, or state dependencies. For network devices to perform filtering, aggregation, feature statistics, and lightweight inference during forwarding, the application message semantics of model service flows, multimodal interaction flows, and agent task flows must be mapped to parseable packet field definitions, trackable connection state semantics, matchable flow-table structures, and executable processing primitive instructions. Two implementation paths are possible. One reuses existing protocol stacks and maintains compatibility through explicit or transparent connections, enabling in-network devices to identify AI messages to be processed using identifiers, extension fields, connection states, or out-of-band metadata supplied by devices or gateways. The other uses custom or extended protocols for AI-native workloads, allowing network devices to parse specific message formats directly and perform in-network processing as packets traverse them. Importantly, parsing encrypted application payloads should not be the default approach. End devices, agent platforms, model-serving platforms, or task orchestration systems may provide the minimum necessary task metadata, such as task type, communication phase, service class, and resource requirements, through controlled interfaces. Networks combine these metadata with observable flow-level features to perform corresponding operations.

(3) In-network intelligent processing primitives and operators. In AI-native networks, in-network processing primitives need to expand from communication operator offloading and acceleration to coordinated intelligent workload processing. Capabilities for flow recognition and classification, data preprocessing, local aggregation, lightweight inference, and anomaly detection should be organized around model service flows, multimodal interaction flows, and agent task flows. For multimodal interactions, for example, edge gateways can extract key frames from video streams, filter low-value data, and tag bitstream features. For agent task flows, network nodes can identify task IDs, invocation chain IDs, tool invocation phases, and result reporting states and translate them into differentiated forwarding, priority assurance, state synchronization, and fallback actions.

(4) Correctness and reliability assurance for intelligent in-network computing. Deterministic processing, such as filtering, aggregation, and statistics, requires management of input scope, message ordering, duplicate packets, retransmission after loss, and intermediate states to prevent errors due to reordering, packet loss, or duplicate computation. Intelligent processing such as lightweight inference requires recording rule and model versions, confidence, timestamps, and evidence scope so that outcomes are explainable and reviewable. In-network intelligent processing must remain subordinate to the primary responsibility of high-speed forwarding. When resources are insufficient, processing anomalies occur, or policies conflict, bypass forwarding, fallback to the cloud, task rollback, and human intervention should be supported to ensure that failures of local intelligence do not undermine basic transport reliability.

(5) In-network intelligent resource pooling and multi-tenant isolation. Caches, ternary content-addressable memory (TCAM), memory, queues, and heterogeneous accelerators such as SmartNICs, DPUs, NPUs, and field-programmable gate arrays (FPGAs) have limited capacity and cannot scale indefinitely. Processing capabilities distributed across switches, routers, SmartNICs, DPUs, edge aggregation nodes, and computing access gateways therefore require unified abstraction, state awareness, pooling, and dynamic scheduling to form an orchestratable, allocatable, and reclaimable pool of in-network intelligent resources. For concurrent workloads involving multiple services, tenants, model service instances, and agent task flows, isolation and scheduling should be based on service priority, SLA class, resource quotas, security domains, and risk levels, with resource reservation and preemption priority for critical workloads.

(6) Programmable data planes and a unified programming framework. Programmable switches and routers, SmartNICs, DPUs, and edge gateways differ in forwarding pipelines, processing resources, programming interfaces, and runtime environments. Low-level programming approaches, including P4, NPL, Micro-C, DPU SDKs, and proprietary vendor interfaces, are also diverse. A unified programming and deployment pipeline is therefore needed from service requirements to device execution. At the upper layer, task graphs, processing operators, message semantics, SLA policies, and security constraints describe requirements. The middle layer performs task decomposition, resource matching, program partitioning, compilation and translation, policy generation, and version management. The lower layer deploys processing logic to different network nodes according to device capabilities, abstracting diverse hardware capabilities into in-network intelligent processing capabilities that can be orchestrated, deployed, updated, and rolled back.

In summary, the value of AI-enhanced in-network computing lies not in turning network devices into general-purpose AI servers, but in augmenting their capabilities while preserving high-speed packet forwarding as their primary function. These capabilities include in-network recognition, near-data processing, local state aggregation, lightweight intelligent decision-making, coordinated scheduling and execution, and graceful degradation and fallback. In the architecture presented in the preceding section, this technology both enables intelligent infrastructure units in the heterogeneous resource layer and supports integrated transmission, computing, and inference services in the Networking for AI domain through lightweight inference and computing coordination.

### 3.1.2 Deterministic Transport over Converged Optical and Packet Networks

Deterministic transport over converged optical and packet networks underpins high-speed networking in the heterogeneous resource layer. Through close coordination of optical-layer transmission and IP-layer forwarding, it supports ultra-broadband elastic transport, low-latency and highly reliable transmission, and deterministic service quality assurance. Its essence is the convergence of traditionally separate optical transport systems and packet switching devices at three levels: physical equipment, protocols, and network management. This capability depends on the co-evolution of colored optical modules, white-box equipment, open operating systems, and unified controllers. Colored optical modules overcome limitations of conventional gray optics in high-capacity, long-distance transmission, allowing routers to directly inject wavelength-specific optical signals into the optical transport layer. White-box equipment and open operating systems decouple hardware and software, increasing flexibility in module adaptation, protocol extension, and service orchestration. Unified controllers provide unified resource modeling, state awareness, path computation, and policy deployment across the IP and optical layers.

The technical architecture adopts three layers based on layered decoupling and converged reconstruction. The hardware layer comprises colored optical engine line cards, coherent colored optical transceivers, modular white-box wavelength-division multiplexing equipment, modular white-box routers, and chassis-based commercial routers; it directly performs service forwarding, optical signal modulation and demodulation, and physical link transport. The protocol layer comprises device operating systems, protocol stacks, and function orchestration components. It uniformly manages basic resources such as line cards, ports, links, and forwarding tables and supports computing awareness, adaptive path selection, colored optical module control, Segment Routing (SR), SR over IPv6 (SRv6), and security protection. Abstraction interfaces such as the Switch Abstraction Interface (SAI) and Open Network Linux Platform (ONLP) unify hardware–software invocation protocols and state synchronization mechanisms. The coordinated scheduling layer integrates transport network management, SDN controllers, and data communications network management to perform cross-layer resource awareness, end-to-end path computation, service policy generation, and joint resource scheduling. This enables service provisioning, path adjustment, and cross-layer resource scheduling to evolve from manual coordination on the order of minutes or hours to automated coordination on the order of seconds or minutes.

Compared with conventional transport infrastructure, converged optical and packet deterministic transport represents five shifts: from independent optical and packet layers to converged coordination; from closed vendor network management to open programmable control; from static wavelength-level configuration to dynamic service-level slicing; from statistical multiplexing and best-effort transmission to deterministic guarantees and predictable experience; and from multiple optical–electrical conversions and equipment layers to simplified link hierarchies and low-power transmission.

AI workload latency comprises multiple components, including terminal access, network transmission, queuing and forwarding, model inference, tool execution, and task orchestration. Deterministic transport over converged optical and packet networks primarily provides guarantees on transmission latency, jitter, packet loss, and bandwidth within a controlled network domain. It does not directly guarantee the processing time of model inference, external tool invocations, or third-party services. Combined service-level targets covering both networking and computing can be established only when computing resources, model instances, and tool execution environments are included in unified resource orchestration, with resource reservation, load control, and verifiable upper bounds on processing latency. This boundary condition is a prerequisite for token-level QoAIS assurance in the architecture described in Section 2.

### 3.1.3 Resource-Layer Support for Networking for AI

The two heterogeneous resource layer technologies jointly support services in the Networking for AI domain of the intelligent function layer. Lossless deterministic transmission is directly built on converged optical and packet deterministic transport; path control, queue scheduling, bandwidth reservation, and fast protection in the coordinated scheduling layer ensure transmission quality for training and inference traffic. Integrated transmission, computing, and inference services combine both technologies: joint orchestration of transmission, computing, and inference corresponds to cross-layer resource orchestration and joint computing and network scheduling in the converged transport scheduling layer; model partitioning and device–network collaborative inference correspond to local inference and edge-assisted decision-making in heterogeneous in-network intelligent nodes; and token-level QoAIS assurance depends on the prerequisites for the combined service-level targets described above. Resource-layer technologies thus expose transport capabilities upward as encapsulated services, linking infrastructure and the intelligent function layer.

## 3.2 Data and Knowledge Plane: Network Knowledge Framework Construction

Constructing a network knowledge framework is the core cognitive support technology of the data and knowledge plane. Its objective is to organize protocol and device knowledge, topological relationships, configuration rules, service paths, alarms, fault cases, handling experience, and real-time operating states into a framework that can be interpreted, queried, reasoned over, updated, and autonomously evolved. This provides factual grounding for large-model-based network reasoning and decision-making, digital twin simulation-based validation, and closed-loop multi-agent collaboration. Unlike conventional static knowledge bases, the knowledge framework of AI-native networks must move beyond offline construction, manual maintenance, and passive querying toward an enhanced framework integrating static knowledge, dynamic data, and real-time experience. It encompasses two aspects.

(1) A multidimensional, self-evolving knowledge framework. The framework integrates three categories of knowledge across multiple dimensions. Static knowledge encompasses relatively stable domain facts such as network protocol semantics, device capability specifications, configuration baselines, operational workflow templates, security policy rules, and fault handling contingency plans. Dynamic data reflect real-time operating conditions, including topology evolution traces, link performance metrics, spatiotemporal traffic distributions, correlated alarm sequences, service path instances, computing node loads, model service instance states, and user experience measurements; they are continuously collected through telemetry and log streams. Real-time experience captures execution feedback from autonomous processes, including policy generation records, simulation validation results, configuration activation traces, abnormal circuit-breaker events, and human-confirmed annotations, accumulating as autonomous loops operate. Unified semantic modeling integrates the three categories into an interoperable whole, which autonomously evolves through a generation–validation–consolidation cycle. Large models for networking extract new entities, relationships, and rules from dynamic data and real-time experience to form candidate knowledge entries, which are incorporated after automatic verification or human confirmation. A knowledge lifecycle assessment mechanism marks or removes outdated knowledge to manage its validity over time.

(2) Knowledge enhancement based on graph-based retrieval-augmented generation (GraphRAG). Conventional vector retrieval uses dense vector matching based on semantic similarity, making it difficult to meet reasoning requirements such as causal-chain tracing in network operations—for example, how a device failure affects a service SLA through link redundancy or how a configuration change propagates along a topology path and triggers cascading alarms. By explicitly modeling network entities and relationships, GraphRAG supports structured subgraph retrieval using multi-hop traversal from query entities along relationship edges, retrieving local subgraphs of related entities rather than isolated text fragments. It enhances the cognitive capabilities of large models for networking along three dimensions: factual grounding, relational constraints, and risk boundaries. Factual grounding retrieves relevant entity attributes, operating states, and provenance and verifies consistency. Relational constraints check whether reasoning paths comply with network topology, protocol rules, and resource dependencies. Risk boundaries identify aggressive policies that may cross security baselines or SLA commitments.

In the network architecture, the network knowledge framework organizes knowledge graph assets in the data and knowledge plane and interfaces with the data flywheel. Continuous ingestion of dynamic data and real-time experience corresponds to the collection and evaluation stages of the flywheel, while consolidation and reuse of knowledge correspond to training and deployment. Network autonomy thereby evolves from model-driven operation to operation jointly driven by models and knowledge.

## 3.3 Intelligent Function Layer: Network Autonomy and AI Workload Support as Dual Drivers

Autonomy in the AI for Networking domain of the intelligent function layer comprises three technologies: large-model-based network reasoning and decision-making, simulation-based validation using network digital twins, and closed-loop multi-agent collaboration for network autonomy. They correspond to the cognitive core, validation environment, and execution entities of the architecture, respectively.

### 3.3.1 AI for Networking: Technologies for Network Autonomy

The AI for Networking domain corresponds to the three architectural modules of large models for networking, network digital twins, and autonomous network agents. Its key technologies are large-model-based network reasoning and decision-making, digital twin simulation-based validation, and closed-loop multi-agent collaboration for network autonomy.

(1) Large-model-based network reasoning and decision-making. As the intelligent hub of the intelligent function layer, this technology addresses how to understand network states, recognize service intent, analyze complex problems, and generate optimization policies. It encompasses the construction of networking-specific large models and collaborative decision-making across multiple models. For the former, network scenarios are highly specialized, tightly constrained, and characterized by multiple concurrent tasks. Tasks such as configuration generation, time-series prediction, and topology analysis differ significantly in their model capability requirements. Networking-specific large models can therefore be built on general-purpose large models and network knowledge frameworks through adaptation mechanisms such as parameter adaptation, knowledge retrieval, expert model invocation, and tool interface adaptation. For training and optimization, corpora are constructed from domain data, including protocol standards, device manuals, configuration examples, alarm logs, operational work orders, topology data, fault cases, policy templates, and execution traces. Supervised fine-tuning (SFT) improves task response capabilities, while parameter-efficient fine-tuning techniques such as low-rank adaptation (LoRA) and prefix tuning acquire specialized capabilities. Expert models are integrated for numerical computation and structural reasoning tasks, while the foundation model handles intent understanding, task organization, result interpretation, and policy generation. Direct preference optimization (DPO) or expert preference optimization further improves policy judgment. Reinforcement learning, combined with digital twins, historical trace replay, and execution feedback, optimizes multi-step autonomous decisions. Finally, engineering techniques such as quantization, distillation, and caching reduce deployment costs and response latency. For collaborative decision-making across models, network decisions are fundamentally constraint satisfaction problems involving trade-offs among multiple objectives. A single model struggles to handle heterogeneous inputs and strict output constraints simultaneously, motivating a multi-model coordination mechanism. A general-purpose large model for networking understands task objectives, interprets user intent, and organizes decision workflows, while specialized models perform topology analysis, time-series prediction, and joint computing and network scheduling. A policy fusion module aggregates, compares, detects conflicts among, and assesses the confidence of model outputs. As shown in Fig. 7 [To be confirmed: the referenced figure is absent from the supplied manuscript], the mechanism comprises three stages: model selection and scheduling, intermediate decision sharing, and multi-model result fusion. The system automatically selects model combinations based on task type, real-time state, risk level, and response deadline; shares intermediate results such as candidate fault root causes, affected services, congested paths, and resource bottlenecks in structured form; and adjudicates conflicting outputs using confidence assessment, rule constraints, knowledge graph verification, historical case comparison, and digital twin validation.

(2) Simulation-based validation using network digital twins. This technology provides policy validation and risk assessment in the intelligent function layer. Its central objective is to construct a dynamic, high-fidelity mapping in digital space that is continuously synchronized with the physical network. This provides a verifiable, replayable, and evaluable parallel environment for network planning, service provisioning, resource scheduling, fault handling, and policy optimization, shifting network autonomy from policy generation toward execution after validation. Network digital twins play three roles. Pre-deployment policy simulation evaluates candidate solutions for feasibility, scope of impact, and risk boundaries, intercepting or revising those that fail. Simulation-based optimization jointly evaluates multiple configurations of paths, computing resources, and other resources and optimizes their parameters. Closed-loop calibration compares production execution with simulation results to continuously refine models of networks, traffic, and faults. Four elements are central to construction: a computable representation of the physical network, real-time synchronization of operating states, a library of simulation models for multiple scenarios, and standardized interfaces to autonomous systems. Architecturally, network digital twins adopt six layers. The data ingestion layer accesses multi-source data such as device resources, topology configurations, link states, traffic matrices, queue states, alarm logs, computing loads, model service states, service SLAs, and agent invocation chains. The twin modeling layer maps devices, links, routes, traffic, services, computing nodes, model services, agent invocation chains, and fault scenarios to digital models, characterizing behavioral mechanisms such as the effects of link congestion on latency and packet loss and of computing load on model response time. The simulation layer simulates changes in network states and the effects of policy execution in digital space. For AI-native networks, it further evaluates model inference latency, continuity of token output, multimodal task completion time, agent invocation success rate, toolchain execution stability, and attainment of critical service SLAs. The policy validation layer checks candidate policies before execution for resource sufficiency, path reachability, policy conflicts, compliance with security rules, completeness of rollback plans, and compliance with approval procedures. Low-risk policies can be executed under controlled conditions after automated validation; high-risk policies require impact analysis, risk assessment, and human approval before execution. The synchronization and calibration layer maintains dynamic consistency between the twin and physical networks, writing back actual execution outcomes to calibrate models. The open service layer encapsulates digital twin capabilities as standardized services. Basic services include network state visualization, path simulation and validation, fault injection exercises, capacity trend assessment, service SLA prediction, and what-if impact analysis. Core services provide autonomous systems with interfaces for automated invocation of policy simulation, risk assessment, and rollback plan generation.

(3) Closed-loop multi-agent collaboration for network autonomy. This technology provides task execution and closed-loop optimization in the intelligent function layer, addressing how complex network tasks can move from human-driven operation to autonomous execution, coordinated handling, and continuous optimization. Its core is the decomposition of complex network tasks into executable, verifiable, and traceable subtasks assigned to specialized agents. Perception agents interpret intent and mirror states; cognitive agents query knowledge and reason about topology; decision agents generate policies and assess risks; validation agents simulate candidate actions and evaluate impacts; and execution agents invoke tools and dispatch policies. Through standardized interfaces, agents delegate tasks, transfer evidence, and make collaborative decisions, forming a closed loop of understanding, cognition, decision-making, validation, and execution. Five coordination mechanisms can be distinguished. Sequential coordination completes the task chain in the order of intent parsing, solution generation, risk validation, policy execution, and outcome evaluation. Parallel coordination assigns knowledge retrieval, data analysis, alarm correlation, and topology analysis to multiple agents concurrently before aggregating results. State-driven coordination allows all agents to share task states, intermediate findings, tool outputs, and execution progress and dynamically adjust task plans. Tool-driven coordination uses MCP to interface with network device APIs, controller interfaces, and platforms for network management, data analysis, alarms, and digital twins. Autonomous learning coordination writes task execution results, human feedback, exceptional rollbacks, policy outcomes, and audit records back to the knowledge framework. In a representative workflow, seven consecutive steps complete a complex task. First, the intent parsing agent converts a natural-language request or raw event into a structured description. Second, the planning agent decomposes the task and specifies dependencies, execution order, and risk levels. Third, knowledge, data, and topology agents concurrently produce cognitive findings from multiple sources. Fourth, the policy agent uses a large model for networking to integrate these findings and generate configuration plans, scheduling policies, or fault handling recommendations. Fifth, the validation agent invokes the digital twin to simulate the policy and assess risks and rollback feasibility. Sixth, the execution agent dispatches configurations, schedules resources, or isolates faults within its authorization scope, recording the entire operational trace. Seventh, the evaluation agent monitors post-execution SLA attainment and changes in network states, writes anomalies, optimization experience, and execution traces back to the knowledge framework, and triggers the next iteration or terminates the loop.

### 3.3.2 Networking for AI: Lossless Deterministic Transmission and Integrated Transmission, Computing, and Inference

Unlike AI for Networking, which addresses the network's own operational tasks, Networking for AI targets AI workload traffic and data, with lossless deterministic transmission and integrated transmission, computing, and inference services as its core capabilities. These capabilities are not independent of the heterogeneous resource layer: their physical implementation relies on converged optical and packet deterministic transport and AI-enhanced in-network computing. The intelligent function layer organizes them as services and provisions them through policies aligned with AI workload objectives, making them available for workload support, scheduling, and evaluation.

(1) Lossless deterministic transmission for training and inference traffic. Model training traffic arises primarily from parameter synchronization and data transfers among computing nodes and is highly sensitive to bandwidth and packet loss. Inference traffic mainly arises from multi-round model invocations and real-time interactions, imposing stringent latency and jitter requirements. Lossless deterministic transmission targets these workloads with lossless forwarding and deterministic latency guarantees as fundamental objectives. Three mechanisms are involved. First, dynamic service-level slicing replaces static wavelength-level configuration to provide differentiated transport for different AI workloads. Second, path control, queue scheduling, bandwidth reservation, and fast protection reduce transmission uncertainty, shifting latency characteristics from statistical multiplexing and best-effort service toward deterministic guarantees and predictable experience. Third, a deterministic transport control engine comprising intent recognition, path computation, policy dispatch, and state feedback enables automated coordination of service provisioning, path adjustment, and cross-layer resource scheduling on the order of seconds or minutes. Its guarantee boundary is limited to transmission latency, jitter, packet loss rate, and bandwidth within controlled network domains. Conditions for combined guarantees with computing-side metrics are discussed below under token-level QoAIS assurance.

(2) Integrated transmission, computing, and inference services. AI task completion quality is jointly determined by transmission, computing, and inference; optimization of any single component is insufficient to ensure end-to-end experience. These integrated services organize network transmission, computing resource scheduling, and model inference into a unified service chain centered on AI task objectives, encompassing three aspects. First, joint orchestration of transmission, computing, and inference relies on a unified orchestration and scheduling system combining transport network management, SDN controllers, and data communications network management. It performs cross-layer resource awareness, end-to-end path computation, service policy generation, and joint resource scheduling to coordinate transmission and computing resource provisioning. Second, model partitioning and device–network collaborative inference use local inference and edge-assisted decision-making capabilities of heterogeneous in-network intelligent nodes to partition latency-sensitive, data-local inference tasks and execute portions at edge and in-network locations. This establishes collaborative device–network–cloud inference, reducing latency and backhaul overhead through near-data processing. Third, token-level QoAIS assurance extends service quality evaluation beyond conventional network metrics to AI task experience metrics, including model inference latency, continuity of token output, multimodal task completion time, agent invocation success rate, toolchain execution stability, and attainment of critical service SLAs. Such assurance presupposes that computing resources, model instances, and tool execution environments are included in unified resource orchestration, with resource reservation, load control, and verifiable upper bounds on processing latency. This establishes combined service-level targets covering networking and computing.

## 3.4 Service Exposure Layer: Intent-Driven AI Service Exposure

The service exposure layer provides the AI-native network interface to users and applications and comprises components including the task and intent entry point, APIs and SDKs, AIaaS, and multi-tenant policies. Its principal objective is the shift from connectivity services to AIaaS. Accordingly, its technologies are organized around four stages: intent access, capability exposure, service provisioning, and resource and policy management. Task intent understanding and structured access convert natural-language requests and service intents into structured task descriptions. API/SDK-based northbound capability exposure supplies network capabilities as services. AIaaS provisioning organizes and delivers model services, agent services, and network capability services; the Internet of Agents technologies underpin agent service provisioning and operation. Multi-tenant resource and policy management establishes isolation and governance boundaries when multiple entities share services.

### 3.4.1 Task Intent Understanding and Structured Access

The task and intent entry point is the starting point of the service exposure layer, accepting two types of input: natural language and service intent, and task descriptions and SLA targets. The key technology performs a two-stage transformation from unstructured intent to structured access. The first stage is intent understanding and task structuring, converting natural-language requests or service events into structured task descriptions containing task type, objectives, scope, constraints, and priority. It can reuse the structured intent parsing mechanism of the intelligent function layer to identify user objectives and service events and generate machine-processable descriptions. For application tasks, it further analyzes task objectives, constraints, context references, authorization scope, and delivery requirements in a unified manner to form executable task representations specifying each subtask's objectives, inputs, outputs, dependencies, required capabilities, executing entity, and failure handling approach. The second stage is SLA target description and mapping. Service-level SLA targets must be mapped to quantifiable resource and policy parameters at each layer, such as SLA class mapping for intelligent in-network processing, SLA mapping for agent gateway adaptation, and registration of service and risk levels in capability descriptions. This translates intent into resource reservation, queue scheduling, and policy control actions in the resource and intelligent function layers. Through these two stages, the task and intent entry point shifts network service organization from connectivity-centric to task-centric provisioning, providing a unified access basis for subsequent capability exposure and service provisioning.

### 3.4.2 API/SDK-Based Northbound Capability Exposure

APIs and SDKs form the unified northbound interface through which the service exposure layer supplies capabilities externally. Their central purpose is to encapsulate network capabilities as services, catalog them, and make them invocable. This approach comprises three levels. First, service encapsulation packages capabilities from each layer into standardized services that upper-layer systems can invoke on demand. For example, digital twins expose state visualization, path simulation and validation, fault injection exercises, capacity trend assessment, and service SLA prediction as open services, while in-network intelligent nodes provide northbound interfaces and policy execution channels through coordination interfaces. Both embody the same principle of service encapsulation. Second, catalog-based management includes paths, bandwidth, computing resources, model routing, and security policies in a searchable, filterable, and governable capability catalog, allowing callers to discover and select capabilities based on task objectives, capability matching, trust levels, and invocation conditions. Third, programmable invocation provides unified requirement description and invocation interfaces through APIs and SDKs. Upper layers describe requirements using task graphs, processing operators, message semantics, SLA policies, and security constraints. Middle layers decompose tasks, match resources, perform compilation and translation, and generate policies; lower layers deploy and execute them. This creates a complete exposure pipeline from requirement description to capability execution. API/SDK exposure expands AI-native network service provision from connectivity alone to capabilities that can be invoked programmatically and orchestrated around tasks.

### 3.4.3 AIaaS Provisioning

AIaaS is the core service form of the service exposure layer and includes three categories: model services, agent services, and network capability services. Model services provide inference and cognitive capabilities as invocable services, drawing on networking-specific large models and expert models to support reasoning, prediction, and decision-making for upper-layer applications and application agents. Their provisioning quality is ensured through mechanisms such as collaborative decision-making across models. Network capability services expose deterministic transmission, in-network computing, computing resource scheduling, model routing, and security policies as services, supporting on-demand and elastic use of network resources by application systems. Agent services are the most ecosystem-oriented of the three. Unlike the capability invocation model of model and network capability services, agent services aim at autonomous execution and collaborative delivery of application tasks. They require agents distributed across individuals, enterprises, industries, devices, networks, model services, and tool systems to be integrated into a unified provisioning and operational framework. Agent service provisioning and operation are therefore supported by four groups of Internet of Agents technologies: identification and discovery, communication and invocation, orchestration and collaboration, and governance and auditing. Unified provisioning of these three service categories completes the transition from connectivity services to AIaaS.

### 3.4.4 Agent Interconnection Technologies for Agent Services

To clarify the scope of technologies underpinning agent services, two classes of agents must first be distinguished. Autonomous network agents in the intelligent function layer manage network devices, links, computing resources, and network services and perform state awareness, fault handling, resource optimization, and operational assurance. Application agents targeted by agent services process user requirements, application data, and business workflows, interpreting service intent, decomposing tasks, and collaborating across agents. Internet of Agents technologies provide the framework for trusted interconnection, coordinated interaction, and capability exposure among application agents around application tasks, enabling discovery, selection, invocation, and cross-entity coordination of models, tools, data, and network services.

(1) Agent identification and discovery. This foundational technology addresses three issues. First, identity uniqueness: agent identifiers must support hierarchical representation of entity identity, deployment instance, service endpoint, and session context, decoupling who an agent is from where it is located to accommodate instance migration, scaling, replica deployment, and cross-domain scheduling. Second, capability describability: on admission, agents must provide structured capability descriptions specifying their names, domains, capability types, inputs and outputs, supported protocols, invocable tools, service levels, risk levels, authentication requirements, authorization methods, availability states, and audit requirements. Third, trust binding: agent identifiers must be bound to organizational identities, user authorizations, device credentials, service certificates, runtime environments, and security policies to form multidimensional trust anchors. High-risk scenarios such as power dispatch, medical services, government approvals, financial payments, and network control require stronger identity credentials, capability proofs, operation authorizations, and runtime environment attestations. Architecturally, this technology comprises five layers: agent identification, capability description, capability registration and service discovery, authentication and authorization, and lifecycle management. They address, respectively, who an agent is, what it can do, where it can be found, whether it can be invoked, and how it is managed over time. The authentication and authorization layer provides fine-grained control over entity delegation, resource scope, action permissions, authorization validity periods, delegation chains, and confirmation of high-risk operations. The lifecycle management layer covers agent creation, registration, activation, modification, suspension, freezing, revocation, and retirement. The mechanism also interfaces with network capability exposure, encapsulating paths, bandwidth, computing resources, model routing, and security policies as services, cataloging them, and making them invocable, thereby establishing an agent-centric capability service platform.

(2) Agent communication and invocation. This technology addresses structured communication, trusted invocation, context propagation, and process tracing among agents and between agents and tools, model services, and application systems. A suitable approach combines semantic unification, protocol compatibility, and gateway adaptation. Semantic unification establishes common models for tasks, sessions, contexts, capabilities, states, security, and auditing. Protocol compatibility leverages interface ecosystems including A2A, MCP, ANP, OpenAPI,

JSON-RPC, enterprise APIs, and industry protocols. Gateway adaptation introduces agent gateways in operator networks and industry private networks for protocol adaptation, semantic translation, and invocation control. Four capabilities are central. First, structured messaging specifications for the task lifecycle unify formats for task requests, context messages, state updates, deliverables, confirmation requests, and error events. Second, task sessions, state machines, and reliable transport mechanisms bind each task to a task ID, session ID, invocation chain ID, context references, tool invocation records, and deliverable records, supporting resumption from checkpoints, human takeover, and exceptional rollback, as well as streaming updates, timeout control, retries, idempotent processing, and error acknowledgments. Third, the tool and context access layer acts as a controlled gateway between agents and external application systems, handling tool and resource catalogs, context retrieval, parameter validation, permission control, protocol adaptation, invocation execution, and result formatting. Fourth, minimum context disclosure and invocation boundary control ensure that each invoked entity receives only the context needed for the current subtask. Sensitive data, enterprise information, payment information, network configurations, and operational credentials require authorization checks, data masking, scope control, and access logging.

(3) Agent orchestration and collaboration. This technology addresses how complex objectives are decomposed into executable subtasks, how execution is allocated among agents and tools, and how dependencies, execution order, state changes, exception recovery, and result aggregation are managed. It is essential to moving the Internet of Agents from isolated invocations to workflow-level collaboration and comprises four key capabilities. First, task parsing and subtask generation uniformly analyze task objectives, constraints, context references, authorization scope, and delivery requirements to form executable task representations, specifying each subtask's objectives, inputs, outputs, dependencies, required capabilities, executing entity, and failure handling. Second, dependency modeling and execution plan generation identify parallel and sequential dependencies among subtasks to form a task topology and generate plans containing subtask ordering, resource and time estimates, concurrency control, and scheduling policies. Risky steps require human confirmation, while long-running steps require waiting, timeout, and fallback mechanisms. Third, multi-entity collaborative execution and resource invocation coordinate agent runtimes, tool services, data services, and human participants to complete tasks using common task states, context references, and result formats, supporting role assignment and result aggregation. Fourth, state management, exception recovery, and result aggregation continuously record task state changes, execution traces, tool invocation results, elapsed-time statistics, and exceptions. Depending on failure type, they trigger retries, wait for input, request human confirmation, or initiate compensating rollback, and aggregate, verify, and synthesize the results of multiple subtasks upon task completion.

(4) Agent governance and auditing. This technology is a trust foundation for the Internet of Agents at scale. It addresses authorization boundaries, risk control, behavior tracing, and accountability throughout agent identity admission, capability discovery, task communication, tool invocation, task orchestration, and result delivery. Four capabilities are central. First, a governance control framework spanning the task chain provides unified management of authorization policies, least privilege, data isolation, sensitive operation confirmation, risk detection, and abnormal termination. Second, governance is embedded throughout task execution, with validation and control points at identity authentication, capability discovery, task interaction, task orchestration, tool invocation, and result delivery. Third, a tamper-proof end-to-end audit trail records key information in structured form, including invoking entities, task identifiers, tool names, input parameters, execution results, timestamps, approval records, and archived logs, enabling audit replay to determine who initiated a task, who executed it, which tools were invoked, and what results were produced. Fourth, a governance feedback and continuous optimization loop uses task execution logs, exception logs, approval records, failure causes, user feedback, and risk events to continuously refine authorization policies, least-privilege rules, sensitive operation lists, risk detection models, and abnormal termination policies. These capabilities establish bounded permissions, traceable processes, interceptable risks, and attributable responsibility, providing four core benefits: end-to-end traceability, early risk warning, demonstrable compliance, and continuous optimization.

#### 3.4.5 Multi-Tenant Resource and Policy Management

Multi-tenant policies provide isolation and governance when multiple tenants share AIaaS, encompassing resources, data, and policies. At the resource level, concurrent scenarios involving multiple service types, tenants, model service instances, and agent task flows require isolation and scheduling based on service priority, SLA class, resource quotas, security domains, and risk levels. Critical workloads may receive resource reservations and preemption priority, while ordinary tasks may degrade to bypass forwarding, migrate to edge clouds, or fall back to cloud processing under resource scarcity, preserving resource and service quality boundaries across tenants. At the data and context level, data boundaries distinguish users, organizations, tenants, tasks, and security domains, preventing unauthorized context propagation and sensitive data leakage. Sensitive data, enterprise information, payment information, network configurations, and operational credentials undergo authorization checks, masking, scope control, and access logging. At the policy level, the governance control framework uniformly manages authorization policies, least privilege, sensitive operation confirmation, risk detection, and abnormal termination, forming tenant- and task-specific policy views and supporting policy synchronization and audit logging when tenant policies change. The combination of these three levels provides isolation, control, and auditing boundaries for cross-organizational and cross-domain service provisioning at the service exposure layer.

The service exposure layer targets application tasks and is supported by Internet of Agents technologies. To clarify technological boundaries, two classes of agents must be distinguished. Autonomous network agents in the intelligent function layer manage network devices, links, computing resources, and network services, providing state awareness, fault handling, resource optimization, and operational assurance. Application agents served by the service exposure layer process user requirements, application data, and business workflows, performing service intent understanding, task decomposition, and cross-agent collaboration.

Internet of Agents technologies encompass agent identification and discovery, communication and invocation, orchestration and collaboration, and governance and auditing, jointly supporting the service exposure layer's transition from connectivity services to AIaaS.

### 3.5 Technical Implementation of Cross-Layer Coordination and the Self-Enhancement Loop

The self-enhancement loop in the architecture described in Section 2 is not a standalone technology but a system-level outcome of coordination among key technologies at different layers. In the data and knowledge plane, the generation–validation–consolidation cycle of the knowledge framework and the data flywheel continuously transform data assets into knowledge and model capabilities. In the intelligent function layer, digital twin synchronization and calibration and multi-agent autonomous learning coordination iteratively improve model fidelity and agent policy capabilities, respectively. In the service exposure layer, the governance and auditing feedback loop continuously refines authorization policies and risk rules. These mechanisms jointly implement the loop in which AI optimizes the network, the network improves AI workload support, workload data feed back into training, and models are continuously enhanced. Four gain evaluation metrics—latency, throughput, task success rate, and resource efficiency—provide quantitative grounds for loop convergence. The three major technology groups and four architectural layers thus coordinate and support one another, jointly driving intelligent evolution across the architecture, infrastructure, and application ecosystem of AI-native networks.

## 4 Representative Applications of AI-Native Networks

By deeply integrating AI with network infrastructure, AI-native networks drive network operation, workload processing, and service provisioning toward intelligence, autonomy, and coordination, enabling intelligent resource awareness, dynamic scheduling, and efficient coordination. Representative applications include autonomous network operations and maintenance, device–network collaborative inference, and collaborative agent services. They address intelligent operation of the network itself, coordinated use of device and network computing resources, and capability interaction and task collaboration among heterogeneous agents, respectively. The following scenarios illustrate the core capabilities and application value of AI-native networks.

## 4.1 Autonomous Network Operations and Maintenance

Autonomous operations and maintenance in AI-native networks integrate large models, multi-agent collaboration, and network automation to shift network operations from traditional human-driven, rule-configured practices toward intelligent perception, autonomous decision-making, and closed-loop execution. To address growing network scale, dynamic service requirements, complex fault correlations, and difficulties in cross-domain operational coordination, the system integrates multi-source state awareness, intelligent analysis, causal reasoning, and autonomous control, enabling global perception, intelligent diagnosis, policy generation, and autonomous execution. Specifically, multi-source heterogeneous data collection and knowledge integration enable real-time awareness of network topology, link states, device operation, and service quality. Large-model reasoning, retrieval-augmented generation (RAG), and causal analysis then detect network anomalies and localize fault root causes. Tasks such as fault monitoring, diagnostic analysis, resource scheduling, and configuration execution are dynamically assigned to appropriate agents to coordinate management of network resources across layers and domains. Finally, policy constraints, execution feedback, outcome evaluation, and exceptional rollback establish a closed loop of perception, analysis, decision-making, execution, and optimization, improving fault handling efficiency, resource utilization, and network reliability in complex, dynamic environments.

Consider anomaly diagnosis and optimization of AI service experience, as illustrated in the figure. AI-native networks deploy an AI service experience agent, a network perception agent, a root cause diagnosis agent, an optimization orchestration agent, and an autonomous network agent, responsible for experience monitoring, state awareness, fault localization, policy generation, and autonomous execution, respectively. The AI service experience agent continuously monitors metrics such as request success rate, TTFT, and generation rate. Upon detecting abnormal service experience, the network perception agent jointly collects link states, network loads, and model inference resource information. The root cause diagnosis agent integrates network knowledge graphs, historical faults, and real-time monitoring data to analyze causes of experience degradation and assess the scope of impact. Based on diagnosis, the optimization orchestration agent generates coordinated policies for path adjustment, bandwidth optimization, model instance switching, and inference task migration, and verifies resources and service quality. The autonomous network agent executes optimization policies within its authorization scope. Agents continuously monitor outcomes and adjust policies through feedback, triggering rollback when necessary. This forms a collaborative agent service loop integrating network state awareness, fault diagnosis, cross-domain resource scheduling, and service experience optimization.

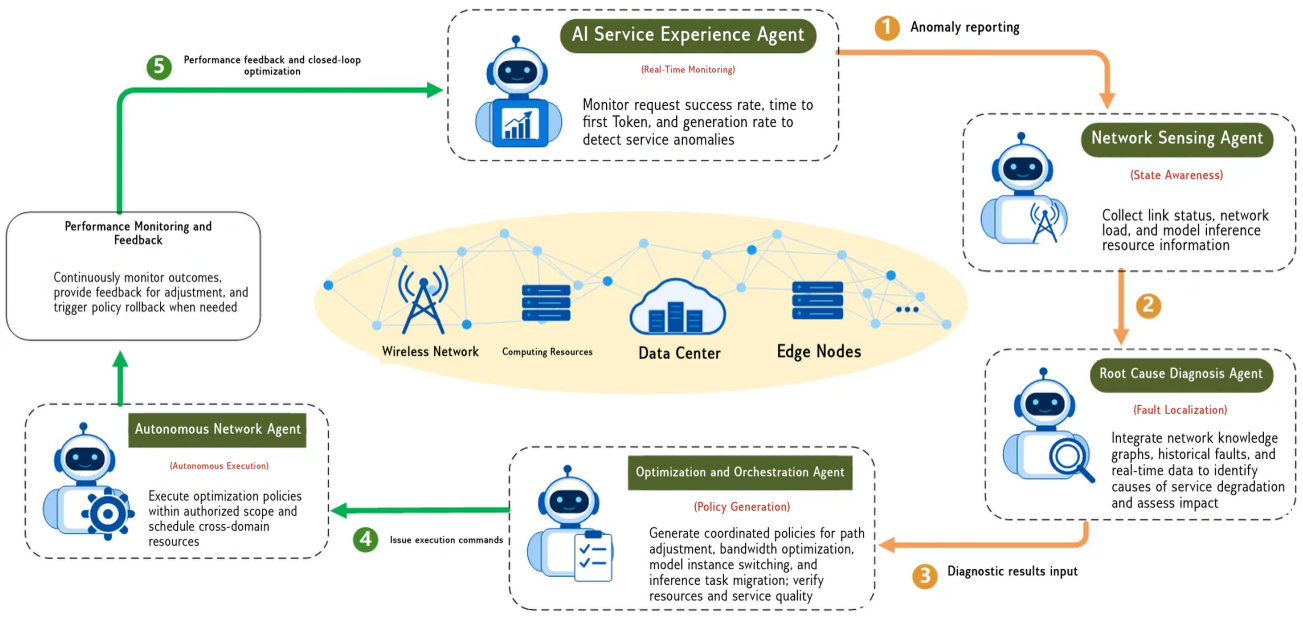

Fig. 2 Anomaly diagnosis and optimization of AI service experience

## 4.2 Device–Network Collaborative Inference

As large-model technologies extend to devices and edges, AI applications are evolving from centralized cloud inference toward distributed intelligent inference involving devices, networks, and edges, imposing greater requirements on model deployment, computing resource coordination, and dynamic inference task scheduling. End devices and edge nodes differ substantially in computing capability, storage capacity, network connectivity, and model service capabilities. A single node may struggle to meet the combined requirements of complex AI tasks for inference accuracy, response latency, and resource overhead. Device–network collaborative inference mechanisms are therefore needed for AI-native workloads. Device intent awareness, network state monitoring, and edge model capability assessment can be combined with task complexity analysis, model capability matching, and network resource awareness to dynamically decompose inference tasks across devices and edge nodes, execute them collaboratively, and fuse results. Model selection, task routing, and inference resource allocation can then be dynamically optimized in response to changes in bandwidth, transmission latency, and computing load, improving device–edge collaborative inference efficiency and QoAIS.

Consider trusted sharing of experimental resources across universities. An agent-based private education network coordinates teacher agents, experimental resource agents, education management agents, and autonomous network agents, forming a closed loop of task understanding, resource discovery, collaborative inference, network scheduling, experiment execution, and feedback-based optimization. A teacher agent generates task descriptions according to experimental requirements, and an education management agent performs identity authentication and permission verification. An experimental resource agent discovers and matches suitable experimental equipment, simulation platforms, and computing resources across universities. Based on task complexity, model capabilities, device computing capabilities, and network states, the device–network collaborative inference mechanism dynamically allocates experimental tasks to teacher devices, on-campus edge nodes, or edge nodes at other universities for collaborative processing, enabling dynamic task decomposition, model selection, and computation offloading. The autonomous network agent dynamically optimizes inter-university transmission paths and network service quality according to the latency, bandwidth, and reliability requirements of inference tasks, ensuring efficient transmission of control instructions, experimental data, and inference results. During experiments, agents continuously monitor network states, computing loads, and experimental progress, dynamically adjust inference nodes and resource allocation policies, and use execution feedback to refine collaborative inference decisions. This enables efficient inter-university sharing of experimental resources and improves device–network collaborative inference efficiency and QoAIS.

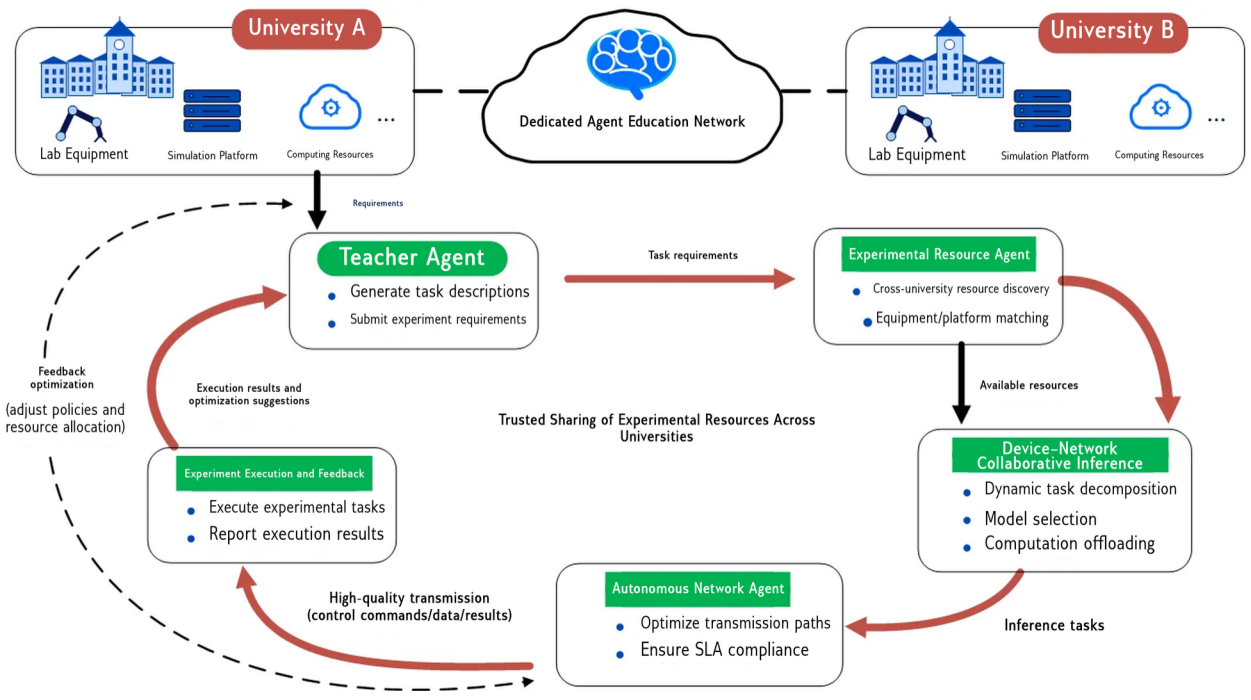

Fig. 3 Trusted sharing of experimental resources across universities

## 4.3 Collaborative Agent Services

Collaborative agent services in AI-native networks integrate large models, multi-agent collaboration, and network intelligence to establish a new intelligent service framework capable of task understanding, capability awareness, dynamic collaboration, and autonomous execution. As AI applications evolve from single-agent execution to collaborative multi-agent processing, agents exhibit heterogeneity in domain knowledge, functional roles, model capabilities, and computing resources, imposing greater requirements on cross-domain interconnection, capability sharing, and collaborative services. Unified agent identity authentication, capability description, and standardized interaction mechanisms enable trusted admission, capability discovery, and service matching for heterogeneous agents. Task semantics understanding, complex task decomposition, agent capability assessment, and resource state awareness decompose complex application requirements into interdependent subtasks and dynamically select agents, allocate tasks, and orchestrate collaboration paths according to task objectives, service quality, and resource constraints. Task state synchronization, execution feedback, and dynamic rescheduling enable cross-domain multi-agent interactions and closed-loop services, improving intelligent service efficiency, resource utilization, and collaborative execution capabilities in complex application scenarios.

Consider detection of abnormal conditions among older adults living alone and coordination with community physicians. At the device side, smartwatches, health monitoring devices, and household sensors collect heart rate, blood pressure, activity status, and environmental information. An older adult's health and care agent monitors daily conditions and performs preliminary anomaly detection. Home gateways and edge nodes deploy lightweight health analysis models that combine historical health records with fall detection, abnormal behavior detection, and health risk assessment. Community and medical institutions use large models and specialized knowledge bases for complex health analysis, assisted diagnosis and treatment, and service decisions, forming a multi-agent collaborative service framework covering home monitoring, health assessment, remote diagnosis and treatment, and emergency response. When the health and care agent detects a suspected anomaly, it coordinates with a family-side agent to confirm the condition and synchronizes anomaly information with a community physician agent. The community physician agent assesses risk using health records and real-time monitoring data and generates health guidance or medical handling recommendations. A community service and emergency response agent coordinates home visits, medical services, and emergency assistance according to risk level. An autonomous network agent provides trusted interconnection, permission control, and network quality assurance for the agents, ensuring reliable transmission of health data, medical information, and emergency instructions. Agents continuously share task states and handling outcomes and dynamically adjust service policies as the anomaly evolves, forming a collaborative agent service loop from anomaly detection and coordinated assessment to service execution and outcome feedback.

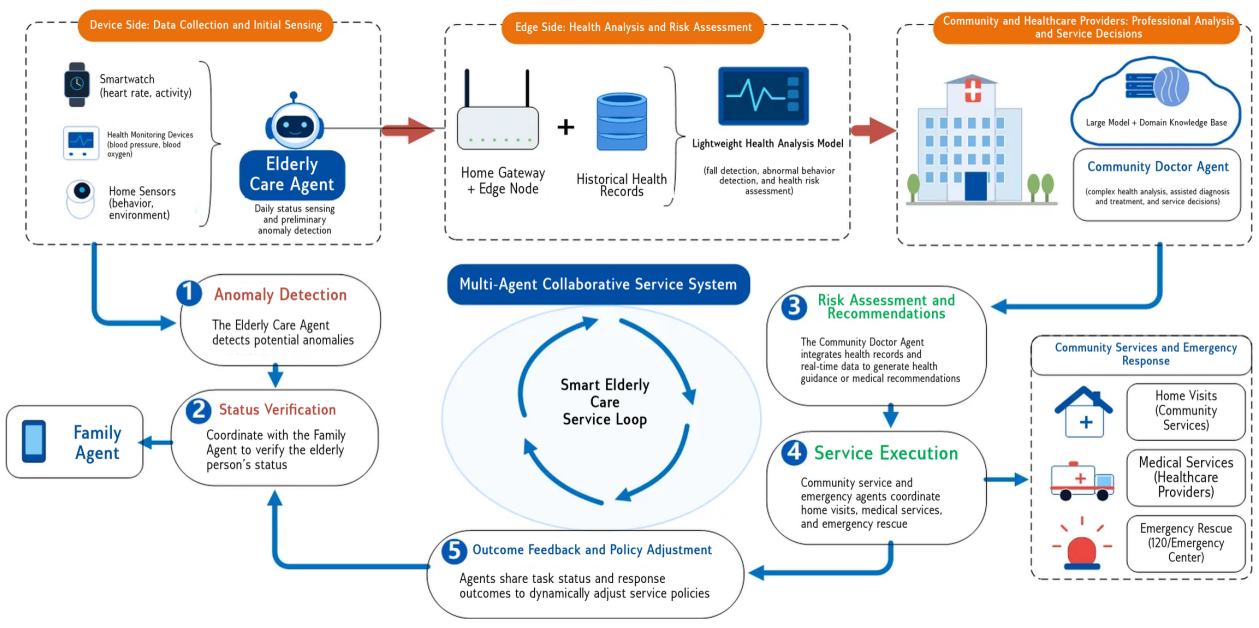

Fig. 4 An example of smart elderly care

# 5 Future Research Directions and Technological Outlook

## 5.1 Agent-Native Networks

With the rapid development of large models and agent technologies, communication participants are gradually evolving from conventional humans, devices, and applications toward agents capable of autonomous perception, task planning, and collaborative decision-making. Existing network architectures were primarily designed for information exchange between humans and applications. In scenarios involving large-scale agent admission, cross-domain task coordination, and dynamic interaction, they still face mismatches between network resource scheduling and agent task requirements, inadequate adaptation of communication mechanisms to agent interaction patterns, and inefficient cross-domain coordination. An agent-native network architecture is therefore needed to move networking from conventional connectivity services toward task-driven operation, intelligent coordination, and autonomous services.

Future research could establish an agent-native network architecture linking agent intent perception, task parsing, network decision-making, and resource execution. Agent intent recognition and semantic understanding could translate task objectives, service quality requirements, and resource constraints into network-recognizable service demands. Agent capability descriptions, service registration and discovery, and dynamic trust assessment could enable trusted admission, capability matching, and cross-domain interoperability among heterogeneous agents. Large-model reasoning could establish dynamic mappings among task requirements, network states, and resource provisioning, allowing joint optimization of task completion quality, end-to-end latency, communication overhead, and computing consumption. Integrating collaborative agent routing, multi-agent reinforcement learning, and autonomous network control could support dynamic orchestration of cross-domain multi-agent tasks, adaptive communication path adjustment, and coordinated allocation of computing, storage, and network resources, improving the timeliness and reliability of agent collaboration in complex network environments. Continuous learning and feedback-based optimization could further allow networks to adjust service policies based on agent interactions, task execution outcomes, and network state changes, forming a closed-loop optimization mechanism for the co-evolution of network capabilities and agent applications. Future research should focus on key technologies such as network service mechanisms oriented toward agent intent, cross-domain interconnection and collaborative orchestration of heterogeneous agents, task-driven joint optimization of computing, networking, and storage, and network autonomy and trust assurance. These directions would promote the evolution from conventional architectures centered on data transmission and connectivity assurance toward agent-native networks centered on agent task execution and collaborative services.

## 5.2 AI-Native Computing-Network Convergence

Current computing-network convergence mainly interconnects and coordinates distributed computing resources through network connectivity. However, as AI workloads grow, models become more complex, and computing demand changes dynamically, challenges remain, including inadequate coordination of computing and network resources, inefficient cross-domain resource scheduling, imprecise matching of task requirements to resource supply, and difficulty ensuring end-to-end service quality. Conventional computing-network coordination relies primarily on static resource configurations and rule-driven scheduling policies, which struggle to accommodate the differentiated computing, storage, bandwidth, latency, and reliability requirements of large-model inference, multi-agent collaboration, and real-time intelligent computing. An AI-native computing-network convergence framework is therefore needed to integrate AI throughout computing resource management, network operational control, and application task scheduling, driving computing and networking from resource interconnection toward intelligent perception, collaborative decision-making, and autonomous optimization.

Future research could integrate unified computing resource modeling, large-model-based intelligent decision-making, and reinforcement learning to establish integrated awareness and coordinated scheduling of computing and network resources for AI tasks. Unified descriptions of heterogeneous resources across dimensions such as computing capability, storage capacity, network bandwidth, transmission latency, energy consumption, and service quality could enable dynamic awareness, unified abstraction, and global orchestration across cloud, edge, device, and multi-domain network environments. Combined with AI task intent recognition, task decomposition, and computing demand prediction, dynamic mappings among task characteristics, model capabilities, resource states, and service quality could jointly optimize model deployment locations, computing resource allocation, network path selection, and transmission policies. Further research on computing-network coordination for end-to-end SLA assurance could incorporate task latency, reliability, throughput, and energy consumption constraints into resource scheduling and network control, dynamically coordinating cross-domain computing scheduling, network path adjustment, and computation migration through hierarchical reinforcement learning, multi-agent decision-making, and online feedback optimization. Other directions include trusted cross-domain sharing of computing and network resources, integrated service interfaces, intelligent autonomous operations and maintenance, and coordinated green and low-carbon optimization. These could improve lifecycle-wide coordination of resource discovery, capability matching, task orchestration, service assurance, and operational optimization, shifting computing and networking from separate construction and independent scheduling toward unified resource abstraction, coordinated service provisioning, and global intelligent orchestration. The goal is an AI-native computing-network convergence framework with global resource awareness, AI task-driven orchestration, end-to-end service quality assurance, and autonomous optimization and evolution.

## 5.3 Cognitive Digital Twin Networks

Current digital twin networks mainly use network state mapping, data-driven modeling, and simulation analysis to represent physical networks virtually and monitor their operation. Challenges remain, including insufficient awareness of network states, inadequate understanding of complex operational mechanisms, limited prediction and decision-making capabilities in dynamic environments, and inadequate co-evolution of twin models and physical networks. Conventional digital twin technologies emphasize visual representation of physical network states and simulation of operational outcomes. They struggle to understand the underlying relationships among network state changes, service requirements, and resource scheduling and to support autonomous reasoning and intelligent decision-making in complex network environments. Cognitive intelligence and autonomous decision-making capabilities are therefore needed to move from state mapping and simulation-driven digital twins toward cognitive digital twin networks capable of environmental understanding, knowledge reasoning, predictive decision-making, and continuous evolution.

Future research could integrate large models for networking, multimodal perception, knowledge graphs, causal reasoning, and reinforcement learning to establish cognitive digital twin networks capable of state awareness, knowledge understanding, cognitive reasoning, decision optimization, and feedback-driven evolution. Integrating heterogeneous multi-source data, including topology, device states, link performance, traffic, and operational logs, could establish real-time mapping and dynamic association between physical networks and digital twins, enabling global awareness, semantic understanding, and knowledge representation of network operating states. Network knowledge graphs, mechanistic models, and large-model reasoning could construct relational cognitive models linking topology, resource states, service behavior, and fault events, improving understanding of operational patterns, anomaly propagation paths, and root causes of complex faults. Further integration of causal reasoning, time-series prediction, and digital twin simulation could use physical–digital interaction, policy simulation, and counterfactual analysis to predict network state evolution and evaluate the effects of resource configurations and control policies on network performance, enabling proactive fault prediction, dynamic resource scheduling, and autonomous operational policy optimization. Research on online twin model calibration, incremental knowledge updates, cross-domain twin collaboration, and human-in-the-loop feedback could promote bidirectional interaction and continuous learning between digital twins and physical networks, improving cognitive accuracy, decision explainability, and autonomous control reliability in complex dynamic environments. These developments would move digital twin networks from passive state mapping toward proactive cognition, predictive decision-making, and autonomous optimization, supporting new intelligent networks with global cognition, intelligent decision-making, and continuous evolution.

## 6 Conclusion

To address the evolving requirements of the intelligent Internet and the Internet of Agents, this paper proposes an AI-native network architecture jointly driven by AI for Networking and Networking for AI, integrating network autonomy and AI workload support into a unified framework. The architecture comprises a heterogeneous resource layer, a data and knowledge plane, an intelligent function layer, and a service exposure layer. Through cross-layer information exchange, a self-enhancement loop, and a performance gain evaluation mechanism, it supports the co-evolution of network capabilities and AI service capabilities. We systematically analyze the key technologies and their interrelationships at each architectural layer and discuss applications of AI-native networks in representative scenarios including autonomous network operations and maintenance, device–network collaborative inference, and collaborative agent services. AI-native networks still face numerous challenges in architecture, technical implementation, and standardization. In particular, further research is required on the trustworthiness of large-model-based network decisions, digital twin model fidelity, cross-domain coordination of heterogeneous resources, and service quality assurance for intelligent applications. Future research should investigate agent-native networks, AI-native computing-network convergence, and cognitive digital twin networks, advancing prototype implementation, performance validation, and standardized adoption of the associated key technologies.

## Acknowledgments

During the preparation of this manuscript, generative AI tools were used to assist with language editing and translation to improve the clarity and readability of the text. The proposed network architecture, technical contributions, and scientific conclusions were developed by the authors. The authors have reviewed and verified the AI-assisted revisions and take full responsibility for the final content of the manuscript.